\documentclass[aps,pra,onecolumn,11pt,superscriptaddress,floatfix,showkeys,longbibliography]{revtex4-2}
\usepackage[T1]{fontenc}
\usepackage[utf8]{inputenc}
\usepackage{lmodern}
\usepackage{amsmath}
\usepackage{graphicx}
\usepackage{microtype}
\usepackage{xcolor}
\usepackage[colorlinks=true,linkcolor=blue!45!black,citecolor=blue!45!black,urlcolor=blue!45!black,breaklinks=true]{hyperref}
\begin{document}
\title{Quantum-Circuit Simulations of Quinone Reduction in Charge-State-Aligned Active Spaces}
\author{Junchao Wang}
\email{wangjunchao11@126.com}
\affiliation{Institute of Big Data, Fudan University, Shanghai, China}
\author{Fan Zhang}
\affiliation{Institute of Big Data, Fudan University, Shanghai, China}
\author{Wei Cao}
\affiliation{Institute of Big Data, Fudan University, Shanghai, China}
\author{Dingyu Wang}
\affiliation{Zhengzhou University, Zhengzhou, China}
\author{Bowen Lei}
\affiliation{Zhengzhou University, Zhengzhou, China}
\author{Mingshuai Ji}
\affiliation{Zhengzhou University, Zhengzhou, China}
\author{Kamal A. Soliman}
\affiliation{Department of Chemistry, Faculty of Science, Benha University, Benha, Egypt}
\begin{abstract}
  Accurate molecular reduction energies require a balanced description of
  two distinct charge states. Here, we present a systematic diagnostic
  benchmark of active-orbital selection, variational circuit depth, and
  configuration sampling for vertical quinone reduction in
  charge-state-aligned active spaces. In noiseless eight- and
  twelve-qubit simulations of benzoquinone and two azulenequinones,
  independently optimized circuits accurately reproduce
  same-Hamiltonian full configuration interaction. Two
  single- and double-excitation layers reduce the maximum individual-state
  error below 0.50~meV (0.473~meV), yet a single correlated layer already
  satisfies the prespecified direct-energy criteria while halving the
  compiled CNOT gate count. Under finite-sampling subspace diagonalization at 50,000 total
  samples, one-layer circuits achieve reduction-energy root-mean-square
  errors of 1.29--13.88~meV, matching two-layer accuracy, whereas
  state-resolved errors reveal substantial error cancellation and
  occasional single-trial excursions above the error threshold. For complete-molecule
  models, occupation-block alignment removes severe frontier-orbital
  mismatch, yet exchange-selected composites based on the singly occupied
  molecular orbital lie farther from the approximate DSD-PBEP86 comparator than
  aligned-frontier composites, and composite discrepancies reach
  $\sim 600$~meV at ten active orbitals. These results identify
  a sufficient circuit depth for the tested quinones and demonstrate that
  orbital correspondence, active-space solver precision, and balanced
  molecular correlation modeling are distinct requirements that cannot
  substitute for one another.%
\end{abstract}
\keywords{quantum computing, quinone reduction, active space selection, variational quantum circuits, sample-based quantum diagonalization, electronic structure}
\maketitle

\section{Introduction}
Quinones offer a molecular setting in which electron attachment directly
informs the design of organic electrode materials. Because their
reduction energetics depend on substitution, ring topology, and the
environment, the neutral molecule and its radical anion form a demanding
pair for testing electronic-structure approximations~\cite{ref1,ref2,ref3}.
Azulenequinones extend this chemistry to a nonbenzenoid fused-ring
framework. Calculations on substituted azulenediones and their lithiated
forms have explored their potential as carbonyl cathode
materials~\cite{ref4}. A compact correlated description of the
electron-accepting step must retain the orbitals relevant to both charge
states. Independent orbital selections can retain different correlation
channels, whereas imposing one orbital basis can restrict charge-specific
relaxation. Atomic-valence projection and corresponding-space
constructions provide established routes to selecting chemically relevant
or mutually consistent active orbitals~\cite{ref5,ref6}. For reduction
energies, however, orbital correspondence alone is insufficient; it must
be paired with an accurate difference between the two correlated state
energies.

Quantum electronic-structure workflows solve the resulting active
Hamiltonians using parameterized circuits~\cite{ref7}. Recent active-space
reaction calculations and sample-based quantum chemistry illustrate the
combination of circuit state preparation with classical treatment of the
remaining problem~\cite{ref8,ref9,ref10}. Quantum-selected configuration
interaction and sample-based quantum diagonalization use measured
configurations to define a subspace for classical
diagonalization~\cite{ref9,ref11}. This approach separates configuration
discovery from coefficient determination. Circuit-based methods have also
been developed for charge-changing energetics: the quantum self-consistent
equation-of-motion method computes vertical ionization potentials and
electron affinities from variational reference states~\cite{ref22}, while
hybrid quantum-reference perturbation theory has been applied to the
relative stability of an anion and its neutral radical~\cite{ref23}. In
addition, quantum simulations of organic battery materials such as
benzoquinone have examined reduction properties, active-orbital selection,
basis-set effects, and correlation beyond the active space~\cite{ref24}.
At the battery and resource level, fault-tolerant algorithms and resource
estimates have targeted Li-ion battery cell voltages and electrolyte
molecules~\cite{ref25,ref26}, and trapped-ion hardware demonstrations have
integrated active-space variational circuits with sampled-subspace
classical diagonalization into end-to-end chemistry workflows~\cite{ref27}.
For a reduction energy, however, the two subspace errors enter with
opposite signs, so a small error in their difference can conceal
inaccurate individual states. Establishing feasibility therefore requires
independent preparation of both charge-state circuits, same-Hamiltonian
classical benchmarking, and explicit evaluation of the individual state
energies alongside their difference.

\begin{figure*}[tp]
  \centering
  \includegraphics[width=0.90\textwidth]{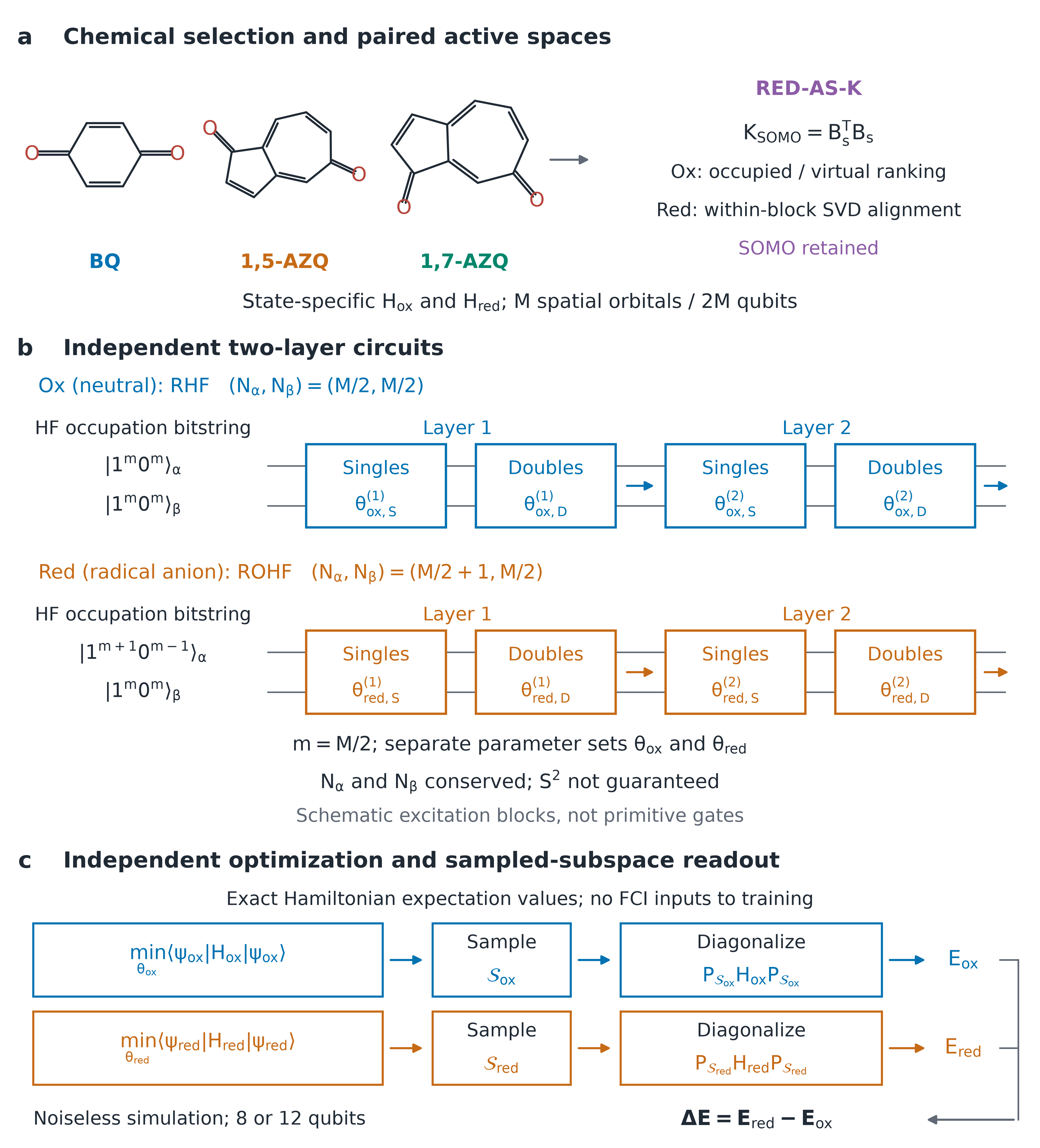}
  \caption{Molecular systems and independent charge-state circuits.
    (a)~SOMO-exchange selection and occupation-block alignment produce
    corresponding active spaces. (b)~Separate restricted Hartree--Fock
    (RHF) and restricted open-shell Hartree--Fock (ROHF) bitstrings
    initialize the neutral and anion sectors; $m = M/2$ for $M$ active
    spatial orbitals, and bitstring
    exponents indicate repeated occupations in increasing orbital-index
    order from left to right within each spin block. The illustrated
    two-layer circuit applies ordered single-then-double excitations with
    independent parameters, whereas the one-layer variant retains only
    the first layer; blocks denote fermionic excitations rather than
    primitive gates. (c)~Each Hamiltonian defines its own energy
    objective, and circuit samples construct separate determinant
    subspaces for classical diagonalization and subsequent energy
    subtraction, including inactive and nuclear constants. All
    calculations are noiseless simulations, and full configuration
    interaction (FCI) information does not enter circuit optimization.}
  \label{fig:systems}
\end{figure*}

Here, we perform a controlled diagnostic benchmark that isolates three
components of a paired-state quantum workflow: cross-charge orbital
selection and alignment, excitation rank and variational circuit depth,
and finite-sampling subspace diagonalization. We use a singly occupied
molecular orbital (SOMO) exchange selector, RED-AS-K, to build
aligned active spaces for benzoquinone (BQ), azulene-1,5-dione
(1,5-AZQ), and azulene-1,7-dione (1,7-AZQ) at four and six active
spatial orbitals (Fig.~\ref{fig:systems}). We benchmark noiseless
circuit accuracy, depth scaling, and sampling errors strictly against
same-Hamiltonian full configuration interaction (FCI), and then evaluate
full-molecule composite models, both independent and aligned canonical
frontier alternatives, and reference diagnostics across up to ten active
orbitals and two substituted azulenequinones. This hierarchical design quantitatively separates
accurate solution of a fixed active Hamiltonian from accurate reduction
energetics for the complete molecule.

\section{Results and Discussion}

\subsection{Charge-State-Aligned Active Spaces and Circuit Formulation}

The observable is the vertical electronic reduction energy at the fixed
neutral geometry $\mathbf{R}_0$,
\begin{equation}
  \Delta E_{\mathrm{vert}} = E_{\mathrm{red}}(\mathbf{R}_0)
  - E_{\mathrm{ox}}(\mathbf{R}_0).
  \label{eq:red}
\end{equation}
A negative value indicates favorable electron attachment within the
chosen electronic model. Neutral singlets and radical-anion doublets are
represented initially by restricted Hartree--Fock (RHF) and restricted
open-shell Hartree--Fock (ROHF) determinants. For an even number $M$ of
active spatial orbitals, the neutral sector contains
$(N_\alpha,N_\beta) = (M/2,M/2)$ electrons, and the anion contains
$(M/2+1,M/2)$. Direct occupation encoding thus requires $2M$ qubits. The
inactive doubly occupied orbitals contribute a constant energy and a
one-electron Coulomb--exchange potential. Correlation within the selected
orbitals is treated at fixed orbitals, as in complete-active-space
configuration interaction (CASCI).

RED-AS-K uses the normalized anion SOMO, $c_s$, to form an exchange
matrix from the metric-orthogonalized density-fitting tensor $B$,
\begin{equation}
  (B_s)_{Q\mu} = \sum_{\nu} B_{Q\mu\nu}(c_s)_{\nu},
  \quad K_s = B_s^{T}B_s.
  \label{eq:ks}
\end{equation}
The expectation value of this positive-semidefinite matrix in a given
orbital measures the exchange coupling of that orbital to the SOMO within the
chosen integral approximation. In the neutral reference, the valence doubly occupied and
virtual blocks are diagonalized separately in $K_s$. The $M/2$
highest-ranked orbitals from each block are retained. The anion active
doubly occupied block is then obtained by singular-value alignment to the
selected neutral occupied block. Its SOMO is kept explicitly, and $M/2-1$
virtual orbitals are aligned to the selected neutral virtual block after
removal of its highest-exchange orbital. This convention associates that
neutral virtual with the attachment channel. Full block definitions are
given in the Supporting Information (SI).

Because the transformations remain within the occupation classes of each
reference, the original determinant can be reconstructed from its inactive
and active occupied orbitals. This property allows charge-specific
orbital relaxation while providing corresponding correlated subspaces.
Across the six circuit settings, the smallest singular value of the
cross-charge active-orbital overlap lies between 0.9731 and 0.9873. These
singular values quantify orbital correspondence, but they do not
determine the energy error, which depends on the correlation retained and
omitted by the selected spaces.

The energy difference in Eq.~\eqref{eq:red} imposes two requirements on
circuit preparation: each charge state must remain in its own
electron-number sector, and both energies must be accurate before
subtraction. We therefore use the same excitation-selection rule for two
independently parameterized circuits, rather than preparing the anion by
attaching an electron to an optimized neutral circuit. The
occupation-preserving orbital transformations provide an explicit
Hartree--Fock (HF) starting bitstring for each state. Fermionic single
excitations mix one-electron substitutions of this reference; double
excitations provide access to correlated superpositions beyond a single
determinant. Restricting both types to unchanged $\alpha$- and $\beta$-spin
electron counts confines the variational search to the intended sector.

For charge state $z$, a circuit with $L$ layers prepares
\begin{equation}
  \begin{aligned}
    |\psi_z\rangle
      &= U_z^{(L)}\cdots U_z^{(1)}|\Phi_z^{\mathrm{HF}}\rangle,\\
    U_z^{(\ell)}
      &= U_{z,K_z}(\theta_{z,\ell,K_z})\cdots
         U_{z,1}(\theta_{z,\ell,1}),\\
    U_{z,k}(\theta)
      &= \exp[\theta\,(T_{z,k}-T_{z,k}^{\dagger})].
  \end{aligned}
  \label{eq:ansatz}
\end{equation}
Here $K_z$ is the number of excitation operators per layer, and the
rightmost operator acts first. Each layer applies all
$(N_\alpha,N_\beta)$-conserving occupied-to-virtual singles followed by all allowed
doubles, in fixed lexicographic order. Occupied and virtual labels always
refer to the input HF determinant. The second layer repeats the list with
new parameters (Fig.~\ref{fig:systems}). This ordered product defines
the ansatz directly, rather than an exact exponential of a summed cluster
operator; its order matters because different excitation generators need
not commute~\cite{ref12}. Fixing the list allows excitation rank and layer
count to be tested separately while keeping the operator-selection
procedure identical across molecules. The circuit conserves
$N_\alpha$ and $N_\beta$, while total-spin purity is evaluated separately.

The initial circuit-sampling experiment uses $L = 2$; the rank and depth
comparison below tests this choice and adds matched-budget sampling at
$L = 1$. Three initial parameter vectors are used for every molecule,
active-space size, and charge state: one zero vector and two small random
vectors. The two charge states share the circuit-construction rule and
optimizer settings, but not their parameters, and no error cancellation
is guaranteed. Optimization minimizes each active-Hamiltonian expectation
value using exact noiseless energies and analytic gradients. FCI
references are evaluated after the three optimizations for each charge
state; neither their amplitudes nor their energy errors enter
initialization or optimization. All 36 two-layer runs are retained.

\subsection{Direct Circuit Accuracy, Depth Ablation, and Gate Verification}

\begin{figure*}[tp]
  \centering
  \includegraphics[width=0.90\textwidth]{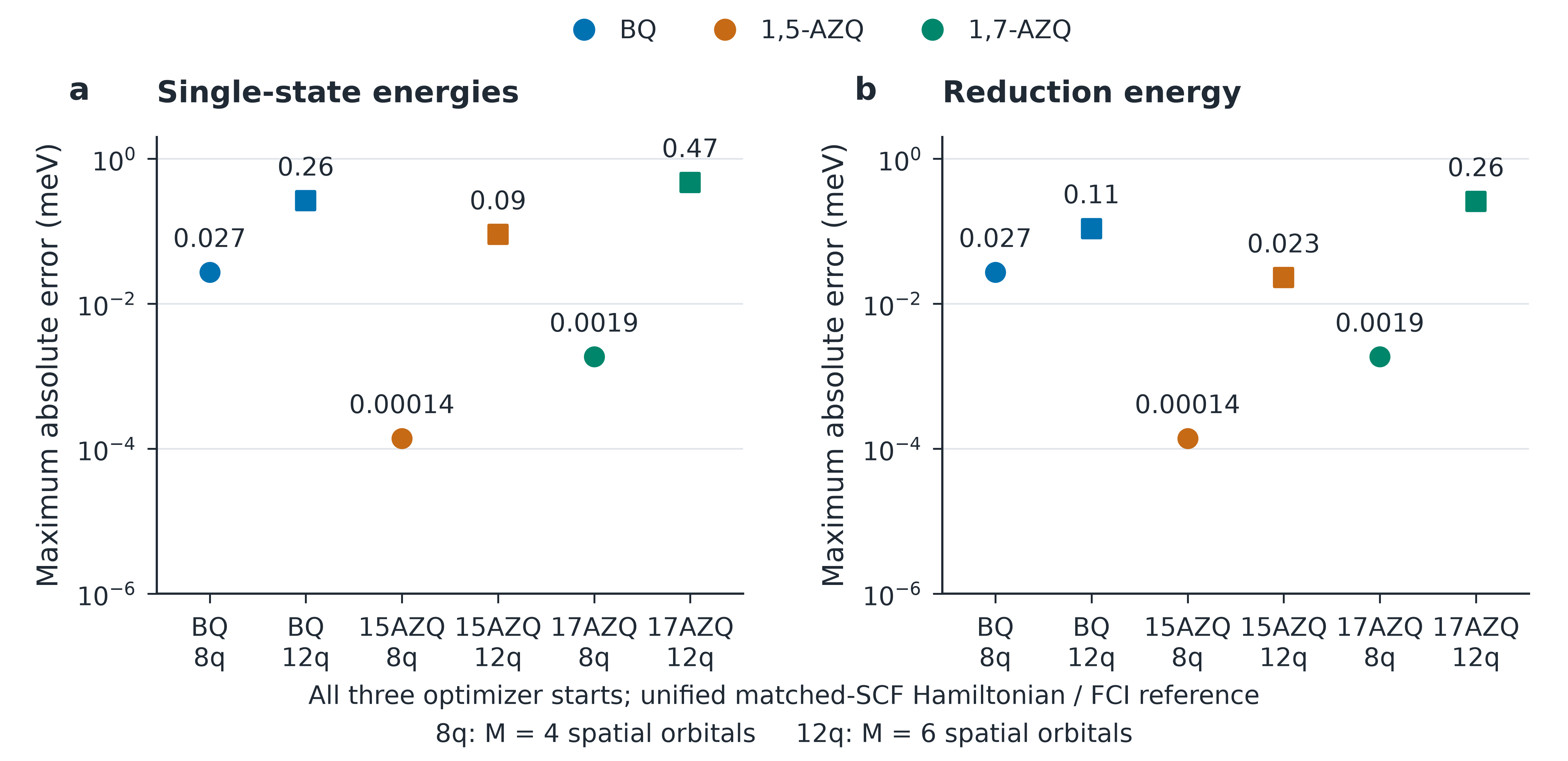}
  \caption{Direct circuit-state agreement with same-Hamiltonian FCI. The
    maximum individual-state error includes both charge states and all
    three initializations in each molecule--space setting.
    Reduction-energy errors pair the two charge states at the same
    initialization index. Eight and twelve qubits correspond to $M = 4$
    and $6$ spatial orbitals. The logarithmic scale resolves the range of
    attained discrepancies. Optimization uses exact energy expectations.}
  \label{fig:fci}
\end{figure*}

The optimized circuits closely reproduce the same-Hamiltonian FCI
energies (Fig.~\ref{fig:fci}). The largest individual-state discrepancy
is 0.473~meV, and the largest absolute error in the paired reduction
energy is 0.258~meV (full-precision values are retained in the SI). Both
occur for 1,7-AZQ with six active orbitals.
All runs satisfy the prespecified direct-energy criteria of 1~mHa per
state and 43.4~meV for the energy difference. Energy agreement and
optimizer termination are distinct diagnostics: 13 runs satisfy the
stopping conditions of the optimizer, while 23 reach the limit of 450
iterations. The reported energies are the attained values, including
iteration-limited runs, with residual gradients and termination messages
retained in the SI.

To examine the ansatz choice, we compare HF, two single-excitation
layers, and one, two, or three single- and double-excitation layers
(SD1, SD2, and SD3, respectively) on the same Hamiltonian pairs
(SI, Fig.~S1). Each optimized variant uses three starts and a
450-iteration ceiling. Singles alone leave a maximum state error of
1.548~eV, close to HF. One, two, and three correlated layers reduce it to
6.528, 0.473, and 0.119~meV, with paired-energy errors of 1.305, 0.258,
and 0.076~meV. One layer already meets the direct-energy criteria. All 36
one-layer optimizations satisfy the stopping criteria, compared with 13
two-layer and 17 three-layer runs; note that these are equal-iteration
rather than equal-cost comparisons. For 1,7-AZQ at $M = 6$, continuation
for up to 1,350 additional iterations after the primary runs lowers the
maximum state errors for SD2 and SD3 to 0.256 and 0.021~meV, respectively;
the SD1 maximum remains 6.528~meV. Optimization budget therefore
contributes to the deeper-circuit residuals, although continuation does
not establish global minima.

An independent gate-level calculation checks that the optimized states
are represented by executable circuit descriptions. Each fermionic
excitation is decomposed using the Jordan--Wigner transformation,
exported in OpenQASM, and reconstructed by simulating the exported X, H,
S, $\mathrm{S}^{\dagger}$, CX, and RZ instructions in the full qubit register.
Across all 36 circuits, the maximum amplitude difference from the
optimization simulator is below $1.10\times10^{-12}$. The circuits
conserve $N_\alpha$ and $N_\beta$, but do not enforce an eigenvalue of
total spin. Their expectation values of $S^2$ differ from the
corresponding FCI values by less than $1.75\times10^{-5}$. Primitive
controlled-NOT (CNOT) counts range from 2,128 to 20,688 before hardware
connectivity is imposed, reflecting the explicit verification compilation
without routing or hardware noise. Because unrouted circuits of this
depth exceed the coherent execution regime of current noisy hardware,
reducing gate counts via shallower layers (as tested below) and future
compilation, operator-ordering, or error-mitigation strategies remains
essential for physical deployment.

\subsection{Finite-Sampling Subspace Diagonalization}

We next sample the optimized circuit states in the occupation basis. At
each total budget of 2,000, 10,000, or 50,000 samples, half of the samples
are assigned to each charge state. The observed determinants are ranked
by frequency, at most 300 are retained, and the Hamiltonian is
diagonalized in their span. Each optimized-state pair is sampled 12 times
at each budget, giving 648 reduction-energy comparisons across the six
settings. These budgets cover only the final configuration-selection step
and exclude the cost of evaluating energy expectations and gradients
during optimization.

\begin{figure*}[tp]
  \centering
  \includegraphics[width=0.72\textwidth]{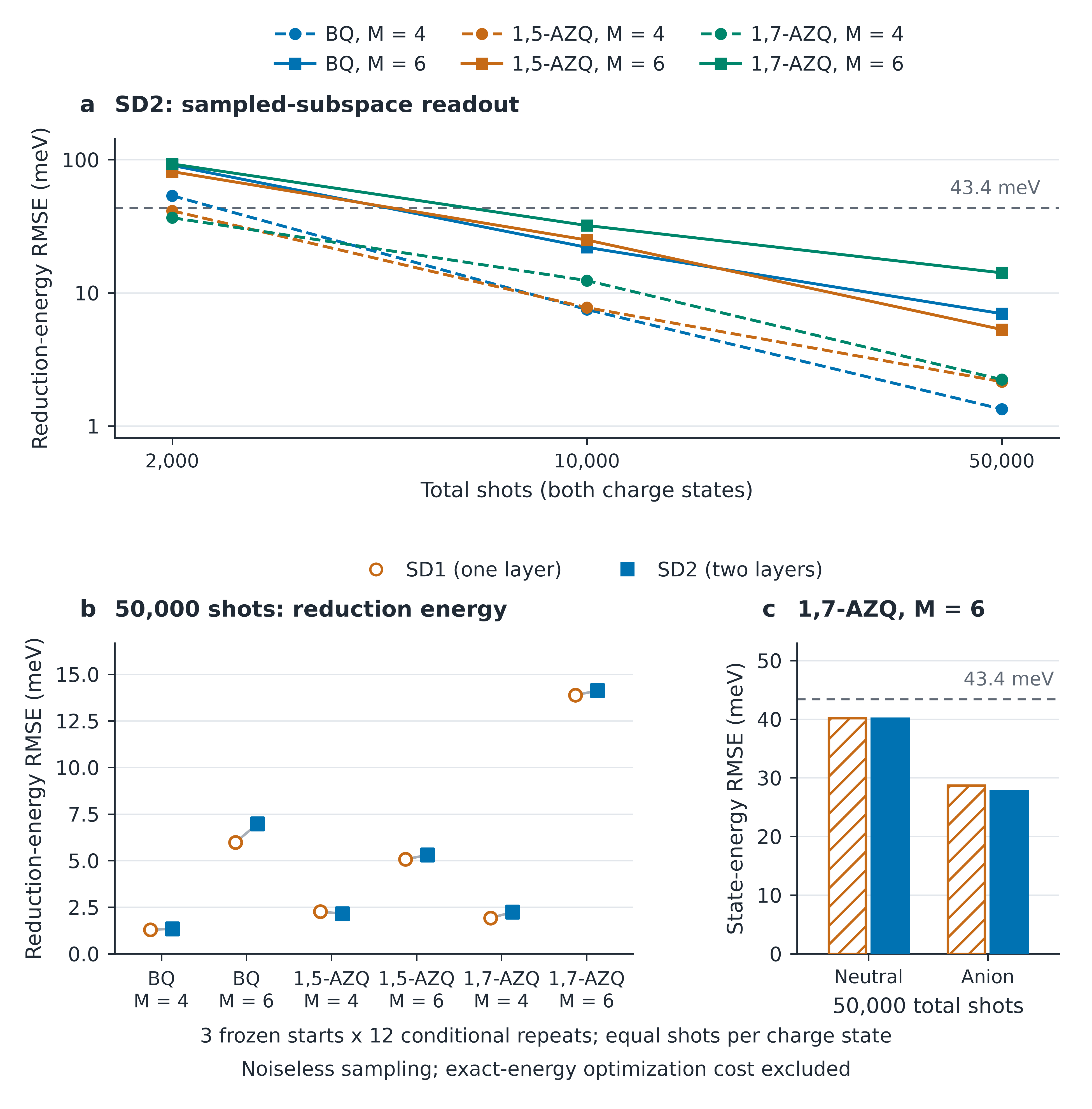}
  \caption{Finite-sampling errors and circuit-depth comparison.
    (a)~Two-layer (SD2) reduction-energy RMSE versus total samples, split
    equally between charge states. Colors identify molecules; dashed
    circles and solid squares denote $M = 4$ and $6$. Both axes are
    logarithmic; lines guide the eye. (b)~One-layer (SD1) and two-layer
    (SD2) reduction-energy RMSEs at 50,000 samples; connectors
    pair settings. (c)~Separate state RMSEs for 1,7-AZQ, $M = 6$, at this
    budget. Each RMSE uses 12 conditional sampling repetitions for each
    of three frozen optimizer-start pairs, not 36 independent training
    runs. Depths share matched random streams. At most 300 determinants
    per state are retained. Dashed 43.4~meV lines mark same-Hamiltonian
    agreement, without a per-trial guarantee. Optimization costs are
    excluded; all results are noiseless simulations.}
  \label{fig:sampling}
\end{figure*}

Let $\delta_z = E_{\mathrm{sub},z}-E_{\mathrm{FCI},z}$ denote the
projected-energy error for charge state $z$. Variational diagonalization
gives $\delta_z \geq 0$ for each fixed Hamiltonian and sector, whereas
the error in the reduction energy is
\begin{equation}
  \epsilon_{\Delta E} = \delta_{\mathrm{red}} - \delta_{\mathrm{ox}}.
  \label{eq:err}
\end{equation}
The root-mean-square error (RMSE) is calculated across the three
initializations and 12 sampling repetitions, with 36 equally weighted
outcomes per setting and budget. At 50,000 total samples, the
reduction-energy RMSEs for BQ, 1,5-AZQ, and 1,7-AZQ are 1.34, 2.15, and
2.23~meV at $M = 4$, and 6.97, 5.30, and 14.12~meV at $M = 6$
(Fig.~\ref{fig:sampling}). The corresponding largest single-state RMSE
is 40.11~meV, for neutral 1,7-AZQ at $M = 6$. At 50,000 total samples,
each setting therefore meets the prespecified 43.4~meV empirical RMSE
criterion for both individual states and their difference. This
threshold, approximately 1~kcal~mol$^{-1}$, specifies agreement with the
active-space reference, not accuracy against experiment.

The larger spaces are more demanding even though their direct circuit
energies remain close to FCI. At $M = 6$, the neutral and anion sectors
have dimensions 400 and 300, respectively. Thus the 300-determinant cap
can truncate the neutral space even with complete sampling, whereas it
can accommodate the entire anion sector. No recorded trial reaches this
cap (the largest selected subspaces contain 119 neutral and 99 anion
determinants), so the observed errors reflect incomplete configuration
sampling rather than truncation at the 300-determinant limit. For 1,7-AZQ
at $M = 6$, the neutral and anion RMSEs at the largest budget are 40.11 and
27.69~meV, while their difference has an RMSE of 14.12~meV. Cancellation
contributes to the energy-difference accuracy, but the separate state
criteria establish that neither state exceeds the selected RMSE target.
These repetitions characterize sampling variability for the tested
circuits rather than uncertainty across a broader molecular population.

The one-layer circuits likewise satisfy the final sampling target across
an additional 648 paired trials run under the same budgets, 12
repetitions per frozen seed, and matched random streams. At 50,000 total
samples, one-layer reduction-energy RMSEs span 1.29--13.88~meV, and the
largest single-state RMSE (40.17~meV) is essentially unchanged from two
layers, so all six settings pass both state and difference criteria.
Moreover, one layer halves the compiled CNOT count and requires 731
exact-energy objective evaluations across 36 optimizations, versus 13,028
for two layers (reflecting noiseless training rather than hardware
measurement cost). Although the one-layer reduction-energy RMSE is
numerically lower in five of six settings (and slightly higher for
1,5-AZQ at $M = 4$, 2.26 versus 2.15~meV), three seed pairs do not
establish statistical superiority, and individual-state RMSE changes are
mixed (Fig.~\ref{fig:sampling}; SI, Fig.~S2). For neutral 1,7-AZQ at
$M = 6$, both depths still exhibit occasional outcomes above 43.4~meV
(8/36 for one layer and 7/36 for two layers; maxima of 55.20 and
50.98~meV), underscoring that empirical RMSE compliance is not a
per-realization guarantee.

\subsection{Molecular Correlation Models, Orbital Selection, and Reference Diagnostics}

Accurately solving an active Hamiltonian leaves the treatment of the
omitted orbitals to be assessed. We examine the composite reduction
energy
\begin{equation}
  \begin{split}
    \Delta E_{\mathrm{comp}}(M) &= \Delta E_{\mathrm{FCI,AS}}(M) \\
    &\quad + \Delta E_{\mathrm{MP2,full}} - \Delta E_{\mathrm{MP2,AS}}(M),
  \end{split}
  \label{eq:comp}
\end{equation}
where MP2 denotes second-order M{\o}ller--Plesset perturbation
theory~\cite{ref13,ref14}. This expression replaces the active-space MP2
contribution with FCI while retaining a perturbative correction from the
larger orbital space. It is an approximate correlation model, with no
full-system variational bound. We evaluate it on BQ, 1,7-AZQ,
3-methoxy-1,7-AZQ, and 3-dimethylamino-1,5-AZQ over $M = 4$, $6$, $8$, and
$10$. DSD-PBEP86 provides a double-hybrid density-functional comparator
where its explicit calculation is available~\cite{ref15}. Hybrid schemes
that couple quantum-computed active-space reference states with classical
perturbative corrections have likewise been examined for charge-state
relative stability~\cite{ref23}, and recent quantum-computing studies of
benzoquinone reduction have highlighted the combined role of
active-orbital selection and correlation beyond the active
space~\cite{ref24}.

An independent audit preserves common ROHF orbitals before spin-specific
semicanonicalization and matches both the auxiliary-basis representation
and the relative Coulomb-metric cutoff to the self-consistent field (SCF)
calculation. Using altered $\alpha$-spin orbitals to reconstruct both spin
densities can otherwise change the doubly occupied subspace and SOMO.
Corrected HF reconstruction agrees with Psi4 within
$1.21\times10^{-8}$~Ha across four molecules, and within
$7.28\times10^{-12}$~Ha for identical density-fitted integrals. Eight
convention-matched small-molecule MP2 checks agree with an independent
comparison calculation within $4.3\times10^{-14}$~Ha. All active-space
calculations, including the circuit, ablation, and sampling Hamiltonians
as well as the full-molecule composite models, use this matched-auxiliary
construction with common preserved reference orbitals. Earlier archived
circuit Hamiltonians based on the legacy spherical JKFIT representation
differed from the matched construction by 0.040--0.117~meV in FCI
reduction energies for BQ and 1,7-AZQ at $M = 4$ and $6$ (SI, Table~S31);
all circuit, ablation, sampling, and molecular-model results reported
here are evaluated on the unified matched-auxiliary Hamiltonians.

A controlled comparison separates exchange ranking from orbital
alignment using the corrected integrals and common reference roots. For
BQ and 1,7-AZQ at $M = 4$ and $6$, we compare RED-AS-K with canonical
frontier selection, either independent in each charge state or followed
by the same occupation-block alignment. In 1,7-AZQ, independent frontier
selection gives minimum cross-state overlap singular values of
$2.6\times10^{-6}$ and $2.2\times10^{-5}$; alignment raises both to
0.9919 and shifts the composite reduction energies by $-89.8$ and
$-89.9$~meV. In BQ, alignment changes the frontier composite by less than
0.065~meV. Orbital correspondence therefore has a system-dependent
energetic effect (SI, Fig.~S3).

Exchange ranking does not outperform aligned frontier selection against
DSD-PBEP86 in these cases. At $M = 6$, the two selectors give composite
energies separated by 261.21~meV for BQ and 332.99~meV for 1,7-AZQ,
despite high cross-state overlaps for both. The squared norms of the
anion SOMO projected onto selected neutral virtual spaces are 0.9747 and
0.9703 for RED-AS-K, versus 0.9970 and 0.9875 for frontier selection.
Squared overlaps with the highest-exchange virtual alone are 0.9747 and
0.9557, supporting its attachment-channel interpretation. Neither this
projection nor cross-state orbital overlap measures the balance of
correlation energies, and proximity to the approximate DSD-PBEP86
comparator does not establish absolute accuracy for either selector.

\begin{figure*}[tp]
  \centering
  \includegraphics[width=0.90\textwidth]{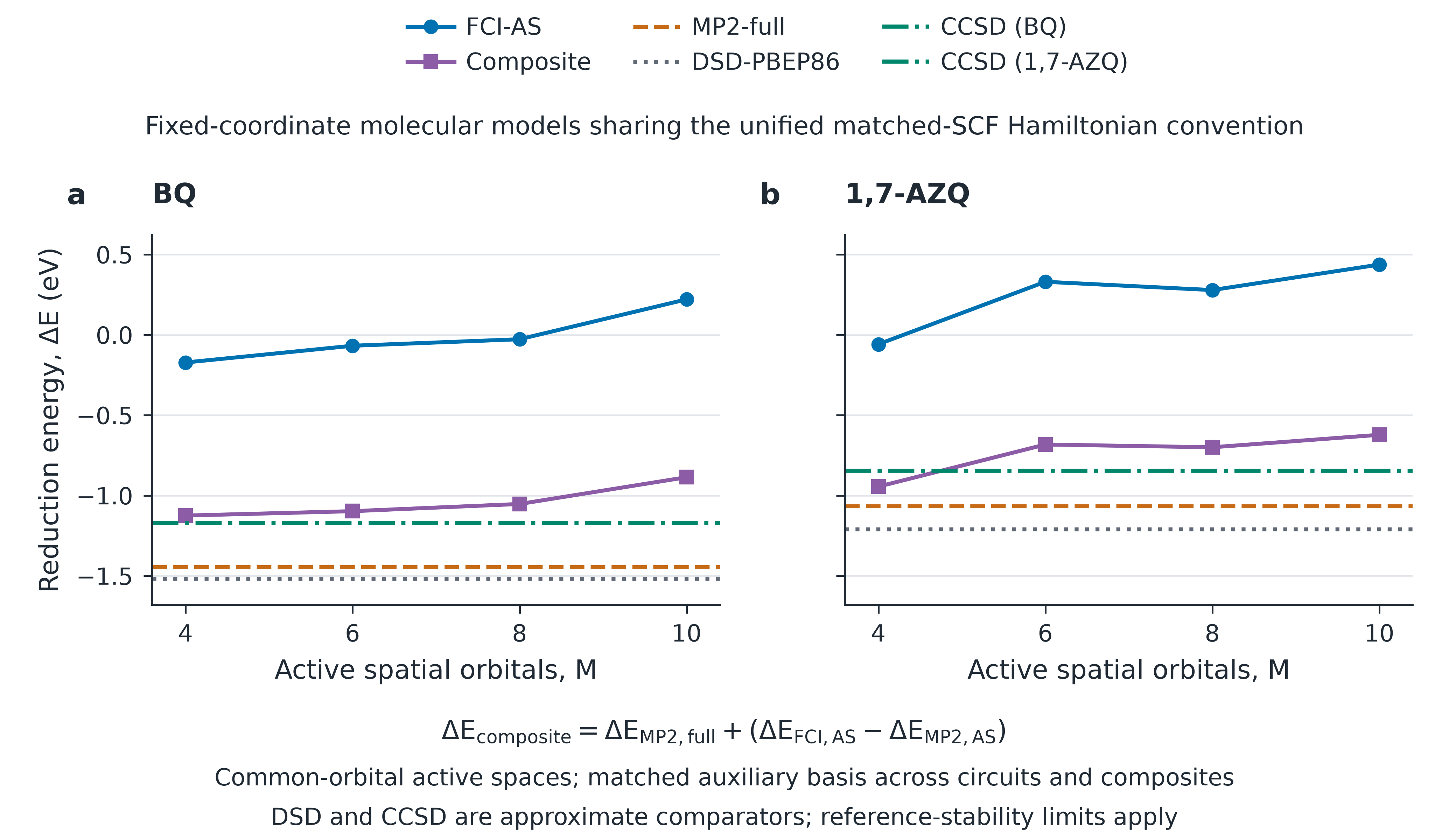}
  \caption{Chemical-model dependence of the vertical reduction energy for
    BQ and 1,7-AZQ. Active-space FCI, full-space MP2, and the composite
    expression in Eq.~\eqref{eq:comp} are compared over $M = 4$--$10$.
    All calculations share preserved common reference orbitals and
    matched density-fitting conventions. DSD-PBEP86 and CCSD are
    approximate comparators. These molecular-model differences are
    distinct from the same-Hamiltonian circuit errors in
    Figs.~\ref{fig:fci} and~\ref{fig:sampling}.}
  \label{fig:model}
\end{figure*}

From $M = 4$ to $M = 10$, the corrected RED-AS-K composites move overall
farther from DSD-PBEP86 (Fig.~\ref{fig:model}; full-precision energies
are tabulated in the SI). For BQ, the composite reduction energy changes
from $-1.125$ to $-0.886$~eV, compared with $-1.444$~eV from full-space
MP2 and $-1.517$~eV from DSD-PBEP86. For 1,7-AZQ, the corresponding
composite values are $-0.945$ and $-0.622$~eV, while full-space MP2 and
DSD-PBEP86 give $-1.066$ and $-1.209$~eV. At $M = 10$, the discrepancies
from DSD-PBEP86 are 630.55 and 587.35~meV. State-resolved decomposition
explains the positive FCI-minus-MP2 corrections: the neutral and anion
corrections are $-1.119$ and $-0.561$~eV for BQ, and $-0.861$ and
$-0.418$~eV for 1,7-AZQ. Greater stabilization of the neutral therefore
raises the reduction difference by 558.13 and 443.70~meV relative to
full-space MP2. Reconstructing the orbital sequence confirms nested
active subspaces for both charge states, with principal-overlap cosines
differing from unity by less than $6.8\times10^{-14}$. The $M = 8$ to $10$
composite shifts remain $+166.49$ and $+77.56$~meV; nested orbital
expansion has not produced converged molecular reduction energies (SI,
Sec.~S13).

Three electronic-structure factors account for this non-monotonic
behavior. First, the active-space FCI is evaluated in fixed RHF and ROHF
orbitals (a CASCI treatment without orbital relaxation), so enlarging $M$
incorporates additional correlated channels without re-optimizing the
underlying orbital basis to rebalance the two charge states. Second, the
state-resolved decomposition shows that replacing active-space MP2 with
FCI stabilizes the closed-shell neutral singlet by roughly twice as much
as the open-shell radical anion, indicating asymmetric MP2 correlation
errors across the two spin states (compounded for both neutral references
by the RHF-to-unrestricted Hartree--Fock instabilities documented below).
Third, the additive composite in Eq.~\eqref{eq:comp} neglects explicit
active--external correlation coupling and lacks a full-system variational
bound, so expanding the active space by SOMO-exchange rank need not
converge monotonically toward a balanced molecular reduction energy.

At $M = 10$, the corrected composites differ from the archived values by
$+0.124$~meV for BQ and $+0.091$~meV for 1,7-AZQ. These net differences
are not isolated estimates of individual implementation effects, because
the reconstructed earlier workflow does not reproduce every archived
energy. Nevertheless, the corrected results retain the large offsets from
DSD-PBEP86, while archive differences are larger for the substituted
derivatives. For 3-methoxy-1,7-AZQ, a supplementary lower-energy ROHF
root gives a $-19.08$~meV change, whereas the fixed neutral-seeded branch
gives $+64.43$~meV. The corresponding change for
3-dimethylamino-1,5-AZQ is $+26.25$~meV. The methoxy derivative admits
distinct converged ROHF solutions under different initial guesses. An
independent atomic-density guess recovers a solution 15.887~mHa below the
neutral-seeded solution and reproduces the earlier lower energy within
$2.5\times10^{-9}$~Ha. Both roots and their separate composite results
are retained in the SI. A converged SCF residual establishes
stationarity, not stability or the global minimum.

Replacing the default freezing of the lowest spin-semicanonical occupied
orbitals with freezing of the pre-semicanonical common-core subspace
changes the full-space MP2 reduction energies by only $+0.0168$~meV for
BQ and $+0.0155$~meV for 1,7-AZQ. This difference is too small to explain
the large composite offsets, although it does not validate the full
correlation replacement in Eq.~\eqref{eq:comp}. The two SOMOs of the
methoxy derivative have an absolute overlap of 0.3120 and oxygen-summed
L\"{o}wdin spin populations of 0.2213 and 0.0375, confirming distinct
attachment-orbital distributions. Their stability remains unverified. In
paired frozen-core density-fitted MP2 calculations, the
anion SOMO overlaps with the 6-31+G(d) reference by 0.9994 and 0.9992 in
aug-cc-pVDZ and aug-cc-pVTZ for BQ, and by 0.9991 in aug-cc-pVDZ for
1,7-AZQ, whereas the corresponding vertical reduction energies shift by $-217$,
$-355$, and $-284$~meV relative to 6-31+G(d), respectively. These large
finite-basis changes show that the molecular energy difference remains
basis sensitive; the calculations do not constitute a complete-basis
extrapolation or an error bound (SI, Sec.~S12).

Frozen-core conventional RHF/ROHF coupled-cluster singles and doubles
(CCSD) gives reduction energies of $-1.170$~eV for BQ and $-0.845$~eV for
1,7-AZQ after both charge states converge. For BQ, RED-AS-K composites
differ from CCSD by $+45.65$, $+72.99$, $+117.77$, and $+284.25$~meV at
$M = 4$, $6$, $8$, and $10$; for 1,7-AZQ, the corresponding differences are
$-99.10$, $+162.79$, $+145.72$, and $+223.28$~meV. The comparison also
alters the apparent selector ranking. For BQ at $M = 6$, RED-AS-K lies
72.99~meV from CCSD and aligned frontier lies 188.22~meV away, whereas
aligned frontier is closer to DSD-PBEP86. For 1,7-AZQ at $M = 6$,
RED-AS-K lies 162.79~meV from CCSD, while aligned frontier lies 170.21~meV
away and independent frontier lies 80.29~meV away, again reversing the
DSD-PBEP86 ordering in which aligned frontier lies 193.87~meV away
versus 526.86~meV for RED-AS-K. Neither approximate comparator
establishes the more accurate selector. Both neutral RHF references
exhibit negative curvature in the RHF-to-unrestricted Hartree--Fock
stability channel (lowest eigenvalues $-0.048818$~Ha for BQ and
$-0.053670$~Ha for 1,7-AZQ) despite positive internal RHF curvature; both
anions pass the tested real internal ROHF check (minimum stability
eigenvalue $+0.003577$~Ha for 1,7-AZQ). For the 1,7-AZQ anion, the CCSD
amplitude diagnostics are also more pronounced than for the neutral state
($T_1$ diagnostic 0.0296 versus 0.0163; $D_1$ diagnostic 0.128 versus
0.065; root-mean-square (RMS) residual $2.1\times10^{-8}$), reflecting non-zero ROHF singles
expectation under nonsemicanonical orbitals and warning against treating
single-reference CCSD here as a strict benchmark. These reference
diagnostics and the finite basis limit the role of CCSD to an additional model
comparison (SI, Secs.~S12--S13). The molecular-model spread remains much larger than
circuit-solving errors, and the tested active-space sequence is not
converged. Equation~\eqref{eq:red} also omits anion geometry relaxation,
thermal and standard-state contributions, solvation, ion pairing, and an
electrode reference, so it describes fixed-geometry electronic attachment
rather than solution reduction potentials or battery voltages.

\section{Conclusion}
These quinone simulations provide a hierarchical
diagnostic view of paired-charge-state quantum workflows by separating
three requirements that cannot substitute for one another: corresponding
active orbitals, accurate active-space circuit solutions, and a balanced
molecular correlation model. First, at the circuit level, double
excitations are indispensable for the tested targets, yet a single
correlated layer (SD1) already meets both direct-energy and 50,000-sample
subspace-diagonalization criteria while halving the compiled CNOT count
and sharply reducing noiseless optimization evaluations relative to two
layers. Second, at the evaluation level, reporting both charge-state
errors alongside their difference is essential for redox observables,
because opposite-sign error cancellation in sampled subspaces can mask
large single-state errors and occasional single-trial excursions above the
error threshold.
Third, at the chemical-modeling level, occupation-block alignment removes
severe frontier-space mismatch in 1,7-AZQ without conferring an accuracy
advantage on SOMO-exchange ranking, and hundred-meV discrepancies from
fixed-orbital composite corrections, basis-set sensitivity, and
reference-state instabilities remain orders of magnitude larger than
active-space circuit errors. Thus, while these noiseless eight- and
twelve-qubit results demonstrate small-model solver feasibility and
identify a resource-efficient circuit depth, quantitative prediction of
molecular reduction energies remains governed by electronic-structure
modeling rather than active-space circuit precision.

\section{Computational Methods}
We use neutral geometries derived at B3LYP/6-31G(d)~\cite{ref16,ref17,ref18}
with density-fitted restricted Kohn--Sham calculations on a (50,194) grid under the GAU\_LOOSE force
criteria, centered and aligned to the heavy-atom principal axes, together
with 6-31+G(d) electronic calculations~\cite{ref19} using RHF neutral and
ROHF anion references in Psi4~\cite{ref20}. Coordinates and molecular
definitions are provided in the SI and reproducibility archive. To verify
these structures, we recomputed single-point B3LYP/6-31G(d)
gradients at the neutral coordinates for all five primary
molecules (BQ, 1,5-AZQ, 1,7-AZQ, 3-methoxy-1,7-AZQ, and
3-dimethylamino-1,5-AZQ). All five satisfy the GAU\_LOOSE force criteria
on the original (50,194) grid (maximum/RMS Cartesian forces
$0.00011$--$0.00240$ / $0.00003$--$0.00085$~Ha/bohr) and on a finer
(99,302) grid (maximum/RMS forces $0.00019$--$0.00237$ /
$0.00005$--$0.00084$~Ha/bohr; SI, Sec.~S12). Frequency verification was not
performed, and all comparisons remain conditional on these fixed neutral
coordinates shared by both charge states. RED-AS-K selects fixed orbitals
without subsequent complete-active-space self-consistent field
optimization. All active-space calculations, including the circuit,
ablation, and sampling Hamiltonians as well as the full-molecule composite
models, use the actual SCF density-fitting auxiliary representation and
retain Coulomb-metric eigenvalues above $10^{-10}$ times the largest
eigenvalue. Deep core orbitals are excluded from active selection, and
the remaining inactive occupied orbitals contribute to the effective
Hamiltonian.

Circuit optimization uses L-BFGS-B with analytic adjoint gradients, a
450-iteration limit, a gradient tolerance of $10^{-7}$~Ha, and a relative
objective tolerance of $10^{-14}$. The three initialization seeds are 17,
29, and 43. The first starts at zero parameters, and the latter two use
normal distributions with standard deviation 0.01. Single and double
excitation lists, their ordering, all parameters, and exported circuits
are provided with the SI. Classical references are obtained through
independently assembled Slater--Condon and tensor-contraction FCI
implementations, with energy and residual checks. Both references use the
same fixed $N_\alpha$ and $N_\beta$ sector, without explicit $S^2$ projection.
Sampling uses the optimized circuit probabilities and independent
reproducible random streams for each charge state, initialization,
budget, and repetition. No readout errors or gate noise are applied, so
no particle-number recovery is required.

The circuit-rank and layer ablation uses the six unified matched-auxiliary
Hamiltonian pairs. It comprises 12 HF evaluations and 144 optimizations:
two single-excitation layers and one, two, or three single-and-double
excitation layers, each over the same three seeds and two charge states.
Gate order, initialization distributions, optimizer tolerances, and the
450-iteration ceiling are unchanged. For 1,7-AZQ at $M = 6$, each of the
18 single-and-double-excitation runs is separately continued for up to
1,350 additional iterations, restarting L-BFGS-B from its terminal
parameters without the previous quasi-Newton history. These continuation
results remain separate from the primary comparison. The one-layer
sampling comparison uses its 36 primary terminal parameter vectors, the
original budgets and determinant cap, and matched random-stream keys,
generating 648 paired reduction-energy trials alongside the matched
two-layer sampling trials.

The corrected active-space HF calculation uses Pulay direct inversion in
the iterative subspace (DIIS) with an
orbital-optimization fallback. Candidates are accepted using simultaneous
stationary-gradient, density-change, and energy-change criteria of
$10^{-8}$, $10^{-8}$, and $10^{-10}$~Ha, respectively. Nonfinite or
unconverged candidates and nonnegative or near-zero MP2 denominators are
rejected. Open-shell MP2 includes singles and same- and opposite-spin
doubles. Full-space MP2 freezes core orbitals after spin-specific
semicanonicalization, whereas the active Hamiltonian fixes a common
doubly occupied inactive space before its MP2 calculation. The difference
between these conventions is quantified separately in the SI. Their
contribution remains part of the composite-model definition. DSD-PBEP86
comparisons use explicit functional calculations, with unavailable
results recorded as missing.

Independent CCSD calculations~\cite{ref21} use conventional integrals,
PK-SCF RHF/ROHF references, and frozen cores with the same atomic basis
set and fixed geometry. Reference-root continuity is checked against the
cached same-state orbitals. Each charge state runs in an isolated process
with separate scratch and a wall-time budget. The original BQ neutral
calculation converged within 1,200~s; a subsequent root-consistent anion
calculation converged in 2,229~s under a 5,400~s budget, after the original
1,200~s attempt timed out. For 1,7-AZQ, the neutral CCSD calculation
converged in 20 iterations at $-533.528309$~Ha, and the anion CCSD
calculation (at 6~GB memory) converged in 35 iterations at
$-533.559378$~Ha (RMS residual $2.1\times10^{-8}$) after retaining the
archived ROHF root, yielding a frozen-core CCSD reduction energy of
$-0.845$~eV. Completed calculations use SCF energy/density
tolerances of $10^{-9}$/$10^{-8}$ and a CCSD residual tolerance of
$10^{-7}$. No perturbative triples result is claimed. Root retention, CCSD
convergence, reference stability, and single-reference diagnostics are
assessed separately. Protocols and unsuccessful attempts are retained in
SI Sec.~S12.

\section*{Supporting Information}
The Supporting Information (SI) PDF, provided as an ancillary file, contains molecular definitions and coordinates, orbital selection and Hamiltonians, circuit design, gate decomposition and resources, excitation-rank and depth ablations, matched-budget one- and two-layer sampling, selector comparisons, geometry-gradient verification, stability and CCSD diagnostics, and historical sensitivity data. Raw energies, parameters, gradients, termination records, and analysis scripts are retained in the reproducibility archive.

\section*{Data Availability}
The accompanying reproducibility archive contains the Hamiltonians, raw
circuit and sampling results, corrected chemical-model data, coordinates,
OpenQASM files, and analysis scripts, and is available from the
corresponding author upon reasonable request.

\bibliography{references}

@article{ref1,
  author  = {Huynh, Mioy T. and Anson, Colin W. and Cavell, Andrew C. and Stahl, Shannon S. and Hammes-Schiffer, Sharon},
  title   = {Quinone 1\,e$^-$ and 2\,e$^-$/2\,H$^+$ Reduction Potentials: Identification and Analysis of Deviations from Systematic Scaling Relationships},
  journal = {J. Am. Chem. Soc.},
  year    = {2016},
  volume  = {138},
  number  = {49},
  pages   = {15903--15910},
  doi     = {10.1021/jacs.6b05797}
}

@article{ref2,
  author  = {Namazian, Mansoor and Coote, Michelle L.},
  title   = {Accurate Calculation of Absolute One-Electron Redox Potentials of Some para-Quinone Derivatives in Acetonitrile},
  journal = {J. Phys. Chem. A},
  year    = {2007},
  volume  = {111},
  number  = {30},
  pages   = {7227--7232},
  doi     = {10.1021/jp0725883}
}

@article{ref3,
  author  = {Elhajj, Sarah and Gozem, Samer},
  title   = {First and Second Reductions in an Aprotic Solvent: Comparing Computational and Experimental One-Electron Reduction Potentials for 345 Quinones},
  journal = {J. Chem. Theory Comput.},
  year    = {2024},
  volume  = {20},
  number  = {14},
  pages   = {6227--6240},
  doi     = {10.1021/acs.jctc.4c00602}
}

@article{ref4,
  author  = {Al-Qurashi, Ohoud and Soliman, Kamal A. and Wazzan, Nuha},
  title   = {Exploring the Structure--Electrochemical Correlation of Substituted Azulene-1,5/7-Dione: Novel Carbonyl Cathodes for Lithium-Ion Battery Technologies},
  journal = {Arabian J. Sci. Eng.},
  year    = {2026},
  volume  = {51},
  number  = {11},
  pages   = {13825--13838},
  doi     = {10.1007/s13369-025-10476-4}
}

@article{ref5,
  author  = {Sayfutyarova, Elvira R. and Sun, Qiming and Chan, Garnet Kin-Lic and Knizia, Gerald},
  title   = {Automated Construction of Molecular Active Spaces from Atomic Valence Orbitals},
  journal = {J. Chem. Theory Comput.},
  year    = {2017},
  volume  = {13},
  number  = {9},
  pages   = {4063--4078},
  doi     = {10.1021/acs.jctc.7b00128}
}

@article{ref6,
  author  = {Bensberg, Moritz and Reiher, Markus},
  title   = {Corresponding Active Orbital Spaces along Chemical Reaction Paths},
  journal = {J. Phys. Chem. Lett.},
  year    = {2023},
  volume  = {14},
  number  = {8},
  pages   = {2112--2118},
  doi     = {10.1021/acs.jpclett.2c03905}
}

@article{ref7,
  author  = {Peruzzo, Alberto and McClean, Jarrod and Shadbolt, Peter and Yung, Man-Hong and Zhou, Xiao-Qi and Love, Peter J. and Aspuru-Guzik, Al{\'a}n and O'Brien, Jeremy L.},
  title   = {A variational eigenvalue solver on a photonic quantum processor},
  journal = {Nat. Commun.},
  year    = {2014},
  volume  = {5},
  number  = {1},
  pages   = {4213},
  doi     = {10.1038/ncomms5213}
}

@article{ref8,
  author  = {Zeng, Xiongzhi and Zhang, Huili and Zhang, Shizheng and Liu, Pei and Linghu, Kehuan and Cui, Jiangyu and Cai, Xiaoxia and Liu, Jie and Li, Zhenyu and Yang, Jinlong},
  title   = {Accurate Chemical Reaction Modeling on a Noisy Intermediate-Scale Quantum Computer with an Active Space-Based Workflow},
  journal = {J. Phys. Chem. Lett.},
  year    = {2025},
  volume  = {16},
  number  = {45},
  pages   = {11709--11716},
  doi     = {10.1021/acs.jpclett.5c02770}
}

@article{ref9,
  author  = {Robledo-Moreno, Javier and Motta, Mario and Haas, Holger and Javadi-Abhari, Ali and Jurcevic, Petar and Kirby, William and Martiel, Simon and Sharma, Kunal and Sharma, Sandeep and Shirakawa, Tomonori and Sitdikov, Iskandar and Sun, Rong-Yang and Sung, Kevin J. and Takita, Maika and Tran, Minh C. and Yunoki, Seiji and Mezzacapo, Antonio},
  title   = {Chemistry beyond the scale of exact diagonalization on a quantum-centric supercomputer},
  journal = {Sci. Adv.},
  year    = {2025},
  volume  = {11},
  number  = {25},
  pages   = {eadu9991},
  doi     = {10.1126/sciadv.adu9991}
}

@article{ref10,
  author  = {Barroca, Marco Antonio and Gujarati, Tanvi P. and Sharma, Vidushi and Neumann Barros Ferreira, Rodrigo and Na, Young-Hye and Giammona, Maxwell and Mezzacapo, Antonio and Wunsch, Benjamin and Steiner, Mathias B.},
  title   = {Scaling active spaces in simulations of surface reactions through sample-based quantum diagonalization},
  journal = {Sci. Rep.},
  year    = {2026},
  volume  = {16},
  number  = {1},
  pages   = {28514},
  doi     = {10.1038/s41598-026-58228-0}
}

@article{ref11,
  author  = {Kanno, Keita and Kohda, Masaya and Imai, Ryosuke and Koh, Sho and Mitarai, Kosuke and Mizukami, Wataru and Nakagawa, Yuya O.},
  title   = {Quantum-selected configuration interaction: Classical diagonalization of Hamiltonians in subspaces selected by quantum computers},
  journal = {Phys. Rev. Res.},
  year    = {2026},
  volume  = {8},
  number  = {2},
  pages   = {023268},
  doi     = {10.1103/dmn4-snfx}
}

@article{ref12,
  author  = {Grimsley, Harper R. and Claudino, Daniel and Economou, Sophia E. and Barnes, Edwin and Mayhall, Nicholas J.},
  title   = {Is the Trotterized UCCSD Ansatz Chemically Well-Defined?},
  journal = {J. Chem. Theory Comput.},
  year    = {2020},
  volume  = {16},
  number  = {1},
  pages   = {1--6},
  doi     = {10.1021/acs.jctc.9b01083}
}

@article{ref13,
  author  = {M{\o}ller, Chr. and Plesset, M. S.},
  title   = {Note on an Approximation Treatment for Many-Electron Systems},
  journal = {Phys. Rev.},
  year    = {1934},
  volume  = {46},
  number  = {7},
  pages   = {618--622},
  doi     = {10.1103/PhysRev.46.618}
}

@article{ref14,
  author  = {Knowles, Peter J. and Andrews, Jamie S. and Amos, Roger D. and Handy, Nicholas C. and Pople, John A.},
  title   = {Restricted M{\o}ller--Plesset theory for open-shell molecules},
  journal = {Chem. Phys. Lett.},
  year    = {1991},
  volume  = {186},
  number  = {2--3},
  pages   = {130--136},
  doi     = {10.1016/S0009-2614(91)85118-G}
}

@article{ref15,
  author  = {Kozuch, Sebastian and Martin, Jan M. L.},
  title   = {DSD-PBEP86: in search of the best double-hybrid DFT with spin-component scaled MP2 and dispersion corrections},
  journal = {Phys. Chem. Chem. Phys.},
  year    = {2011},
  volume  = {13},
  number  = {45},
  pages   = {20104},
  doi     = {10.1039/c1cp22592h}
}

@article{ref16,
  author  = {Becke, Axel D.},
  title   = {Density-functional thermochemistry. III. The role of exact exchange},
  journal = {J. Chem. Phys.},
  year    = {1993},
  volume  = {98},
  number  = {7},
  pages   = {5648--5652},
  doi     = {10.1063/1.464913}
}

@article{ref17,
  author  = {Lee, Chengteh and Yang, Weitao and Parr, Robert G.},
  title   = {Development of the Colle-Salvetti correlation-energy formula into a functional of the electron density},
  journal = {Phys. Rev. B},
  year    = {1988},
  volume  = {37},
  number  = {2},
  pages   = {785--789},
  doi     = {10.1103/PhysRevB.37.785}
}

@article{ref18,
  author  = {Hariharan, P. C. and Pople, J. A.},
  title   = {The influence of polarization functions on molecular orbital hydrogenation energies},
  journal = {Theor. Chim. Acta},
  year    = {1973},
  volume  = {28},
  number  = {3},
  pages   = {213--222},
  doi     = {10.1007/BF00533485}
}

@article{ref19,
  author  = {Clark, Timothy and Chandrasekhar, Jayaraman and Spitznagel, G{\"u}nther W. and von Ragu{\'e} Schleyer, Paul},
  title   = {Efficient diffuse function-augmented basis sets for anion calculations. III. The 3-21+G basis set for first-row elements, Li--F},
  journal = {J. Comput. Chem.},
  year    = {1983},
  volume  = {4},
  number  = {3},
  pages   = {294--301},
  doi     = {10.1002/jcc.540040303}
}

@article{ref20,
  author  = {Smith, Daniel G. A. and Burns, Lori A. and Simmonett, Andrew C. and Parrish, Robert M. and Schieber, Matthew C. and Galvelis, Raimondas and Kraus, Peter and Kruse, Holger and Di Remigio, Roberto and Alenaizan, Asem and James, Andrew M. and Lehtola, Susi and Misiewicz, Jonathon P. and Scheurer, Maximilian and Shaw, Robert A. and Schriber, Jeffrey B. and Xie, Yi and Glick, Zachary L. and Sirianni, Dominic A. and O'Brien, Joseph Senan and Waldrop, Jonathan M. and Kumar, Ashutosh and Hohenstein, Edward G. and Pritchard, Benjamin P. and Brooks, Bernard R. and Schaefer, III, Henry F. and Sokolov, Alexander Yu. and Patkowski, Konrad and DePrince, III, A. Eugene and Bozkaya, U{\u{g}}ur and King, Rollin A. and Evangelista, Francesco A. and Turney, Justin M. and Crawford, T. Daniel and Sherrill, C. David},
  title   = {Psi4 1.4: Open-source software for high-throughput quantum chemistry},
  journal = {J. Chem. Phys.},
  year    = {2020},
  volume  = {152},
  number  = {18},
  pages   = {184108},
  doi     = {10.1063/5.0006002}
}

@article{ref21,
  author  = {Purvis, George D. and Bartlett, Rodney J.},
  title   = {A full coupled-cluster singles and doubles model: The inclusion of disconnected triples},
  journal = {J. Chem. Phys.},
  year    = {1982},
  volume  = {76},
  number  = {4},
  pages   = {1910--1918},
  doi     = {10.1063/1.443164}
}

@article{ref22,
  author  = {Asthana, Ayush and Kumar, Ashutosh and Abraham, Vibin and Grimsley, Harper and Zhang, Yu and Cincio, Lukasz and Tretiak, Sergei and Dub, Pavel A. and Economou, Sophia E. and Barnes, Edwin and Mayhall, Nicholas J.},
  title   = {Quantum self-consistent equation-of-motion method for computing molecular excitation energies, ionization potentials, and electron affinities on a quantum computer},
  journal = {Chem. Sci.},
  year    = {2023},
  volume  = {14},
  number  = {9},
  pages   = {2405--2418},
  doi     = {10.1039/d2sc05371c}
}

@article{ref23,
  author  = {Tammaro, Alessandro and Galli, Davide E. and Rice, Julia E. and Motta, Mario},
  title   = {{N}-Electron Valence Perturbation Theory with Reference Wave Functions from Quantum Computing: Application to the Relative Stability of Hydroxide Anion and Hydroxyl Radical},
  journal = {J. Phys. Chem. A},
  year    = {2023},
  volume  = {127},
  number  = {3},
  pages   = {817--827},
  doi     = {10.1021/acs.jpca.2c07653}
}

@misc{ref24,
  author        = {Novak, Filip and Heitk{\"a}mper, Juliane and Tsevas, Andreas and Nikacevic, Pavle and Walter, Elias and Omran, Lorenz and Cadavid, Alejandro and Hegade, Narendra N. and Dalal, Archismita and Pandey, Mahul and F{\"u}chsel, Gernot and Horstmann, Birger},
  title         = {Calculating Reduction Properties of Organic Battery Materials using Quantum Computers: How Close are Current Quantum Simulations to Reality?},
  year          = {2026},
  eprint        = {2612.07492},
  archivePrefix = {arXiv},
  primaryClass  = {quant-ph}
}

@article{ref25,
  author  = {Delgado, Alain and Casares, Pablo A. M. and dos Reis, Roberto and Shokrian Zini, Modjtaba and Campos, Roberto and Cruz-Hern{\'a}ndez, Norge and Voigt, Arne-Christian and Lowe, Angus and Jahangiri, Soran and Martin-Delgado, M. A. and Mueller, Jonathan E. and Arrazola, Juan Miguel},
  title   = {Simulating key properties of lithium-ion batteries with a fault-tolerant quantum computer},
  journal = {Phys. Rev. A},
  year    = {2022},
  volume  = {106},
  number  = {3},
  pages   = {032428},
  doi     = {10.1103/PhysRevA.106.032428}
}

@article{ref26,
  author  = {Kim, Isaac H. and Liu, Ye-Hua and Pallister, Sam and Pol, William and Roberts, Sam and Lee, Eunseok},
  title   = {Fault-tolerant resource estimate for quantum chemical simulations: Case study on {Li}-ion battery electrolyte molecules},
  journal = {Phys. Rev. Res.},
  year    = {2022},
  volume  = {4},
  number  = {2},
  pages   = {023019},
  doi     = {10.1103/PhysRevResearch.4.023019}
}

@article{ref27,
  author  = {N{\"u}tzel, Ludwig and Gresch, Alexander and Hehn, Lukas and Marti, Lucas and Freund, Robert and Steiner, Alex and Marciniak, Christian D. and Eckstein, Timo and Stockinger, Nina and Wolf, Stefan and Monz, Thomas and K{\"u}hn, Michael and Hartmann, Michael J.},
  title   = {Solving an industrially relevant quantum chemistry problem on quantum hardware},
  journal = {Quantum Sci. Technol.},
  year    = {2025},
  volume  = {10},
  number  = {1},
  pages   = {015066},
  doi     = {10.1088/2058-9565/ad9ed3}
}

\end{document}